\documentclass[twocolumn,longtitle]{article}
\usepackage{epsfig,amsmath,amsfonts,amssymb,setspace,multirow,textcomp}
\usepackage[T1]{fontenc}
\usepackage{graphicx}
\usepackage{xcolor} 
\newcommand{\revnew}[1]{#1}
\newcommand{\revminor}[1]{#1}
\usepackage{stfloats} 
\usepackage{amsmath}

\newcommand*{\ReceivedDate}{}
\newcommand{\RevisedDate}{29 November 2026 and 29 December 2026}
\newcommand*{\AcceptedDate}{}
\renewcommand*{\AcceptedDate}{29 December 2026}
\newcommand{\ManuscriptStatus}{\ifx\AcceptedDate\empty Revised manuscript\else Accepted manuscript\fi}
\usepackage{fancyhdr}
\fancypagestyle{firstpage}{
    \fancyhf{}
    \fancyhead[L]{\footnotesize Advances in Astronomy and Space Physics}
    \fancyhead[R]{\footnotesize\ManuscriptStatus}
    \fancyfoot[C]{\small\thepage}

}

\renewenvironment{thebibliography}[1]{\begin{oldthebibliography}{#1}\setlength{\parskip}{0ex}\setlength{\itemsep}{0ex}}{\end{oldthebibliography}}

\usepackage{enumerate}
\usepackage{caption}
\usepackage{cases}
\usepackage{multicol}
\usepackage{cite}
\usepackage{hyperref}
\usepackage{ulem}
\hypersetup{colorlinks = true, citecolor = {blue}, urlcolor = {blue}, linkcolor={blue}}

\begin{document}
\setlength{\textfloatsep}{10pt plus 2pt minus 2pt}
\setlength{\dbltextfloatsep}{10pt plus 2pt minus 2pt}
\setlength{\floatsep}{8pt plus 2pt minus 2pt}
\setlength{\dblfloatsep}{8pt plus 2pt minus 2pt}
\setlength{\intextsep}{8pt plus 2pt minus 2pt}

\fontsize{11}{11}\selectfont 

\twocolumn[{
  \title{\revnew{Local Kinematics of the Galactic Disk from Open Clusters in Gaia DR3}}
  \author{\textsl{S. Ta\c{s}demir$^{1,*}$}}
  \date{\vspace*{-6ex}}
  \maketitle
  
  \begin{center} 
    {\footnotesize $^{1}$Programme of Astronomy and Space Sciences, Institute of Graduate Studies in Science, Istanbul University,  34116, Istanbul, T\"{u}rkiye}
  \end{center}
  \begin{center}
    {\footnotesize\itshape
      \ifx\ReceivedDate\empty
        Revised \RevisedDate
      \else
        Received \ReceivedDate; revised \RevisedDate
      \fi
      \ifx\AcceptedDate\empty\else; accepted \AcceptedDate\fi}
  \end{center}
    \vspace*{-1\baselineskip} 
  
  \begin{abstract}

    \revnew{We investigate the kinematic structure of the Galactic disk in the solar neighbourhood using Gaia Data Release 3 (Gaia DR3) observations of 422 open clusters (OCs) initially selected within 1.1~kpc. Cluster membership was determined with UPMASK, and cluster-level astrometric and astrophysical parameters were derived from member stars. Space velocity components ($U,V,W$) were computed for 375 OCs with isochrone distances $d\leq1$~kpc using \textsc{galpy}. We estimate the classical Oort constants for cumulative age-selected subsamples and the solar motion relative to the Local Standard of Rest (LSR) from Gaussian fits to the corrected cluster velocity distributions. The observed total velocity dispersion increases across the adopted age bins, and an empirical age--velocity dispersion relation (AVR) is presented. The results provide local kinematic estimates within the adopted model and sample selection.}\\[1ex]
     {Key words:} (Galaxy:) solar neighbourhood, kinematics and dynamics, evolution
  \end{abstract}
  \vspace*{2ex} 
}]
\thispagestyle{firstpage}
\begingroup
\renewcommand{\thefootnote}{\fnsymbol{footnote}}
\footnotetext[1]{Corresponding author: \texttt{\href{mailto:tasdemirr.seval@gmail.com}{tasdemirr.seval@gmail.com}}}
\endgroup

\section*{\sc introduction}
Open clusters (OCs) are fundamental tracers of the structure, chemical evolution, and dynamical history of the Galactic thin disk \cite{Friel1995, CantatGaudin2020}, since their
coeval, chemically homogeneous stellar members share a common space motion inherited from their parent molecular cloud \cite{Lada2003}. \revnew{Cluster-level averages provide estimates of ensemble distances, ages and space velocities \cite{GaiaCollaboration2018,GaiaDR3}.}

\revnew{Gaia-based OC samples provide tracers of local Galactic dynamics. Their velocity field can be used to estimate the classical Oort constants $A$ and $B$ \cite{Oort1927,Bovy2017}, and their age-dependent velocity dispersion can inform discussions of disk heating \cite{Spitzer1951,Nordstrom2004,Tarricq2021}. The present study combines these diagnostics with estimates of solar motion relative to the LSR using a single Gaia DR3 cluster sample.}

\revnew{We analyse 422 OCs initially selected within 1.1~kpc of the Sun and use the 375 clusters with isochrone distances $d\leq1$~kpc for the Oort constants, solar-motion estimates and empirical AVR. The following sections describe the data and methods, results, discussion and conclusions.}

\section*{\sc Data and Methodology}

\begin{figure}[!ht]
\centering
\includegraphics[width=\linewidth]{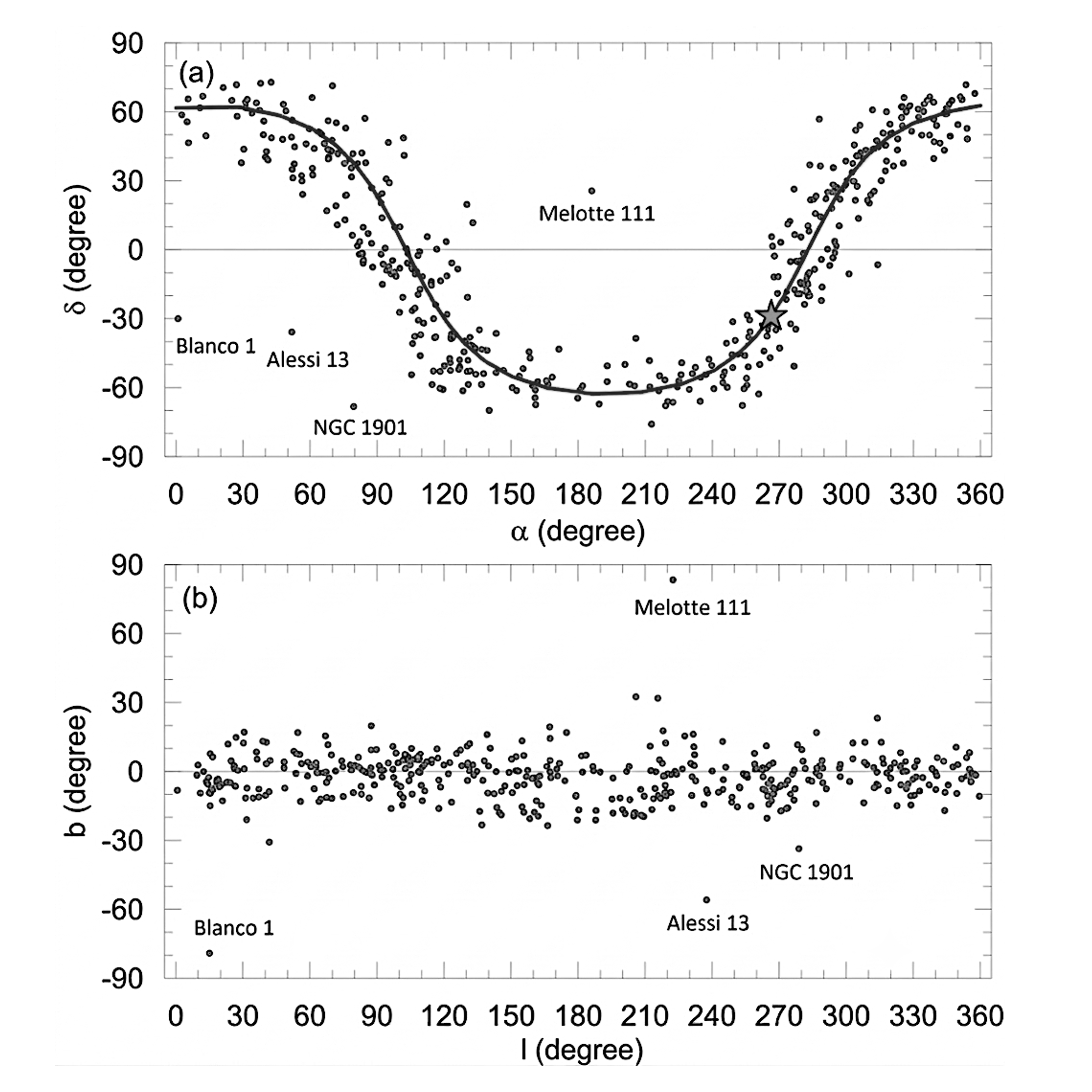}
\caption{Equatorial ($\alpha,\delta$; a) and Galactic ($l,b$; b) coordinates of the 422 open
clusters studied in this work. The red curve marks the Galactic plane and the green star symbol
marks the Galactic centre.}
\label{fig:skydist}
\end{figure}

\revnew{Photometric, astrometric and spectroscopic data were obtained from Gaia DR3 \cite{GaiaDR3} for stars in the projected fields of 422 previously catalogued OCs \cite{CantatGaudin2020}, initially selected within 1.1~kpc allowing for the 10\% distance uncertainty of the source catalogue. Figure~\ref{fig:skydist} shows the spatial distribution. Membership was assigned using UPMASK \cite{KroneMartins2014}. Cluster proper-motion components were represented by the medians of member stars with $P\geq0.5$; their adopted errors were the member-star standard deviations divided by $\sqrt{N_{\rm mem}}$, conventional standard-error estimates rather than covariance-aware median uncertainties. Cluster parallaxes were represented by Gaussian centres fitted to the member-star parallax histograms at the same threshold, with formal centre errors.}

\revnew{Mean radial velocities were determined for all 375 clusters in the kinematic sample from weighted averages of individual Gaia DR3 member-star radial velocities, taking individual measurement uncertainties into account following \cite{Soubiran2018}. The recorded numbers of RV members sum to 15,989, range from 2 to 499 per cluster, and have a median of 28. A total of 374, 367 and 342 clusters have at least 3, 5 and 10 RV members, respectively. A membership probability threshold of $P\geq0.5$ was generally adopted for mean RV determination, with more restrictive selections for a small subset to reduce possible field-star contamination. Thresholds of 0.5, 0.7, 0.8 and 0.9 were used for 362, 1, 1 and 11 clusters, respectively. Further sample statistics are provided in Appendix~\ref{app:sample}.}

\revnew{Distance, colour excess $E(G_{BP}-G_{RP})$, age and metallicity were estimated by main-sequence fitting to PARSEC isochrones \cite{Bressan2012}. Spectroscopic metallicities from the literature were held fixed for 196 of the 422 clusters; for the remaining 226, metallicity and the other parameters were fitted simultaneously. Within the kinematic sample, 175 clusters have literature metallicities and 200 lack them. \revminor{Photometric ages may be sensitive to metallicity uncertainties, especially without spectroscopic constraints. Their systematic impact has not been quantified; the age-perturbation tests address random age uncertainties and do not account for metallicity-dependent systematic offsets.}}

\begin{figure*}[!t]
\centering
\includegraphics[width=\textwidth]{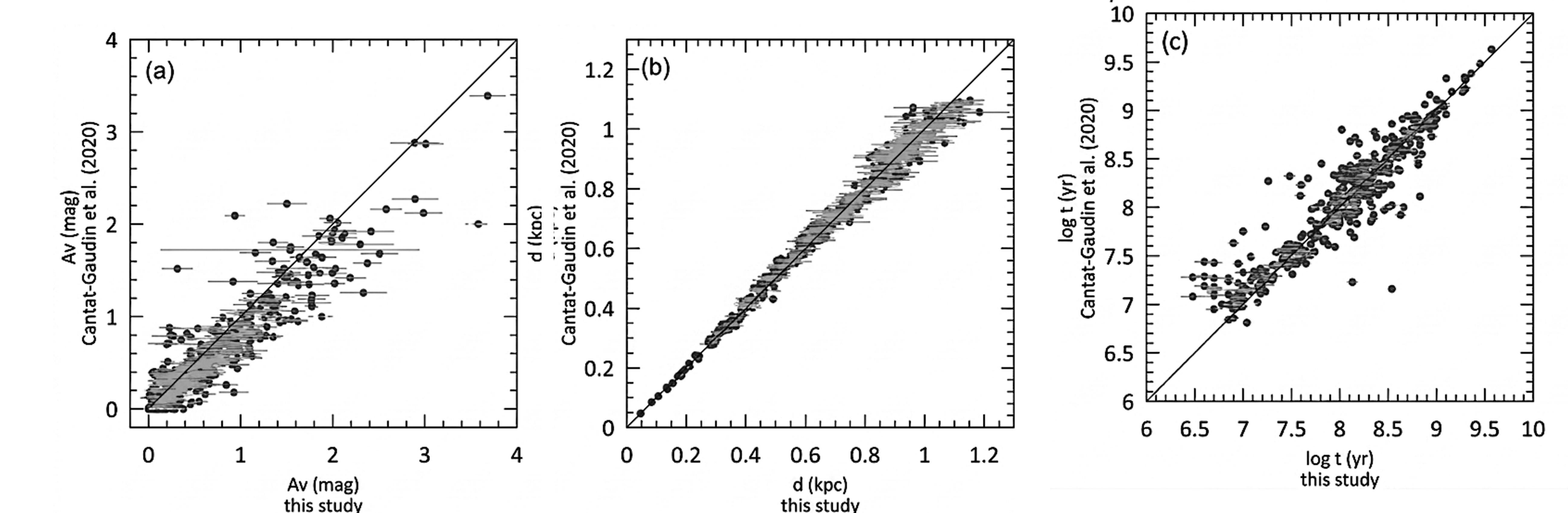}

\caption{Comparison of $A_V$, heliocentric distance ($d$), and $\log t$ derived in this study with \cite{CantatGaudin2020}. Black lines indicate the $1:1$ relation, while grey bars denote the uncertainties. 
}
\label{fig:comparison}
\end{figure*}

\revnew{The derived extinction, distance and age estimates are compared with literature determinations in Fig.~\ref{fig:comparison}.}

\revnew{The kinematic analysis uses the 375 clusters selected by isochrone distance ($d\leq1$~kpc). The fits are based on cluster-level quantities or their grouped summaries; individual stars do not enter the subsequent regressions directly. The nominal fits use unweighted least-squares methods. Heliocentric space velocities $(U,V,W)$ were computed with \textsc{galpy} \cite{Bovy2015} using equatorial coordinates, isochrone distances, median proper-motion components and mean radial velocities. The positive $U,V,W$ directions are toward the Galactic centre, in the direction of Galactic rotation, and toward the north Galactic pole, respectively. For the nominal Galactic rotation analysis we adopted $R_0=8$~kpc and $V_0=220$~km~s$^{-1}$, the latter being the conventional IAU circular speed \cite{KerrLyndenBell1986}.}

\revnew{The adopted space-velocity uncertainties were calculated using the analytical propagation of \cite{JohnsonSoderblom1987}, with parallax, proper-motion and radial-velocity uncertainties and fixed coordinate-transformation matrices. \revminor{Off-diagonal Gaia astrometric covariance terms were omitted. The adopted velocity uncertainties are based on parallax propagation, whereas the nominal velocities use isochrone distances. They therefore do not represent a full covariance-aware uncertainty propagation on the isochrone distance scale. The velocity perturbation tests are conditional on these approximate errors.}}

The classical Oort constants follow from the first-order expansion of the differential rotation
field \cite{Oort1927}:

\begin{gather}
V_r = A\,d\sin(2l), \qquad V_t = d\left[A\cos(2l) + B\right], \label{eq:oort_main} \\
\begin{aligned}
\text{where} \qquad A &= \frac{1}{2}\left[\frac{V_0}{R_0} - \left(\frac{dV(R)}{dR}\right)_{R_0}\right], \\
B &= -\frac{1}{2}\left[\frac{V_0}{R_0} + \left(\frac{dV(R)}{dR}\right)_{R_0}\right].
\end{aligned} \nonumber
\end{gather}

where $l$ is Galactic longitude and $d$ heliocentric distance.

\revnew{In the adopted radial-velocity prescription, $R=[R_0^2+(d\cos b)^2-2R_0d\cos b\cos l]^{1/2}$ and $V(R)=(R/R_0)[V_R/\sin l+V_0]$, where $V_R$ is the adopted heliocentric radial velocity and $b$ is Galactic latitude. This prescription neglects the latitude projection factor in the velocity term and is sensitive to small $|\sin l|$; the resulting constants are conditional on this approximation.}

\revnew{To estimate the radial gradient of the Galactic rotation velocity ($dV/dR$), the clusters were sorted by their Galactocentric distances and grouped into nearly equal-sized bins. For the full sample of 375 OCs, the first nine bins contain 37 clusters each and the final bin contains 42. An unweighted ordinary least-squares regression was fitted to the median Galactocentric distance and median rotational velocity of each bin, rather than to individual member stars. The same procedure was applied to the cumulative age-selected subsamples (nominal upper age limits of 210, 420 and 630~Myr), using their respective grouped medians (6, 9 and 8 bins, respectively). The nominal age limits and results are listed in Table~\ref{tab:oort}. The uncertainty in $dV/dR$ is the standard error of the fitted slope. With $R_0$ and $V_0$ held fixed, analytical propagation of this uncertainty gives}
\begin{equation}
\sigma_A=\sigma_B=\frac{1}{2}\sigma_{dV/dR}.
\label{eq:oort_uncertainty}
\end{equation}

\revnew{These uncertainties are conditional on the adopted Galactic parameters and regression model. We assessed sensitivity to distance and radial-velocity uncertainties using 10,000 Monte Carlo realizations per scenario, recalculating the grouped-median fits for the fixed sample (Appendix~\ref{app:oort}).
The classical Oort formulation represents a first-order approximation to the local Galactic velocity field and assumes that the large-scale rotation can be described primarily by an axisymmetric differential rotation model. Given the spatial restriction of our sample to the solar neighbourhood ($d \leq 1$ kpc), this framework provides a practical description of the local rotational kinematics. However, non-axisymmetric motions and higher-order spatial variations are not explicitly separated in this approach.}

\begin{figure*}[!t]
\centering
\includegraphics[width=0.43\linewidth]{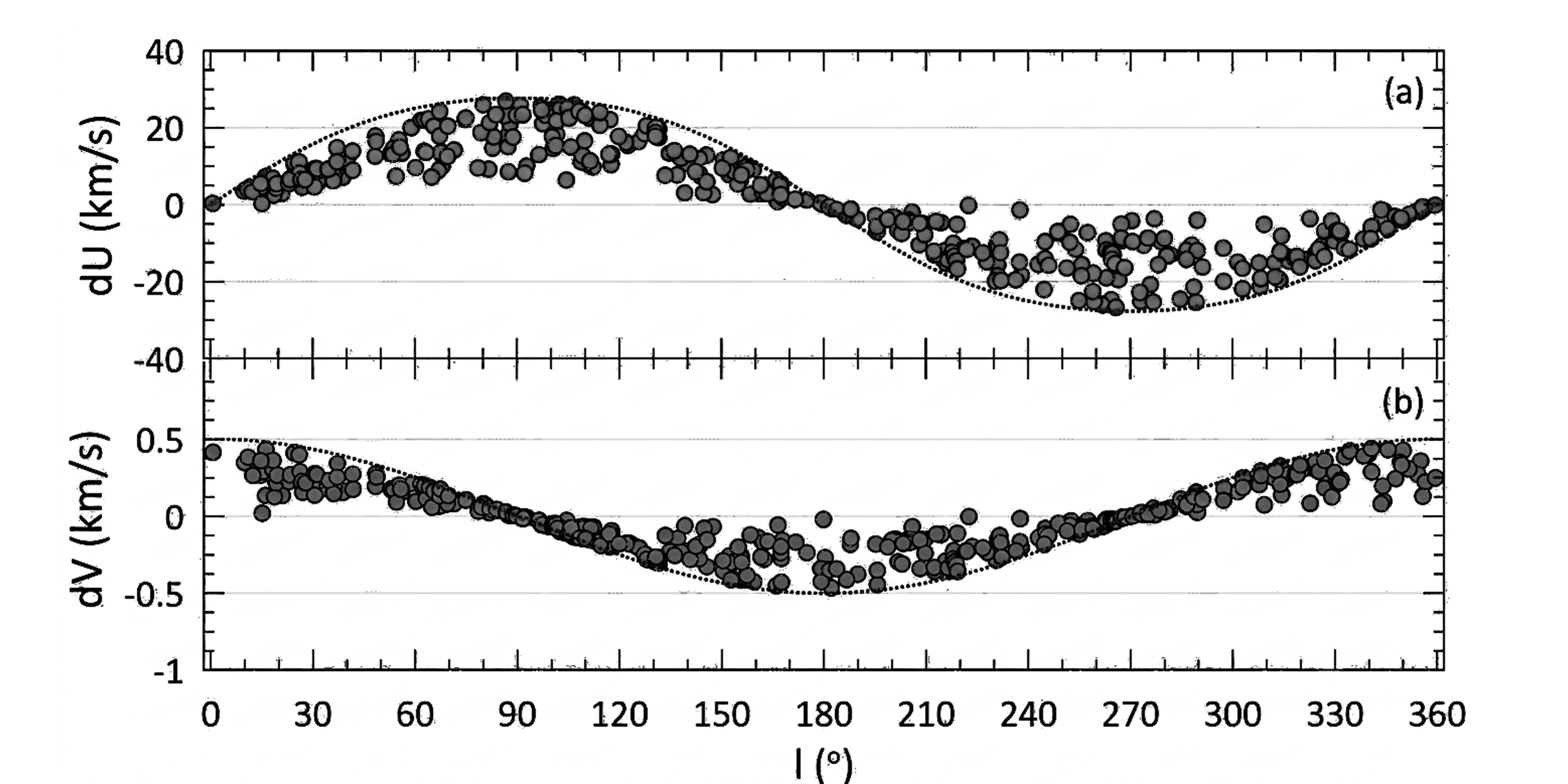}
\par\smallskip

\includegraphics[width=\linewidth]{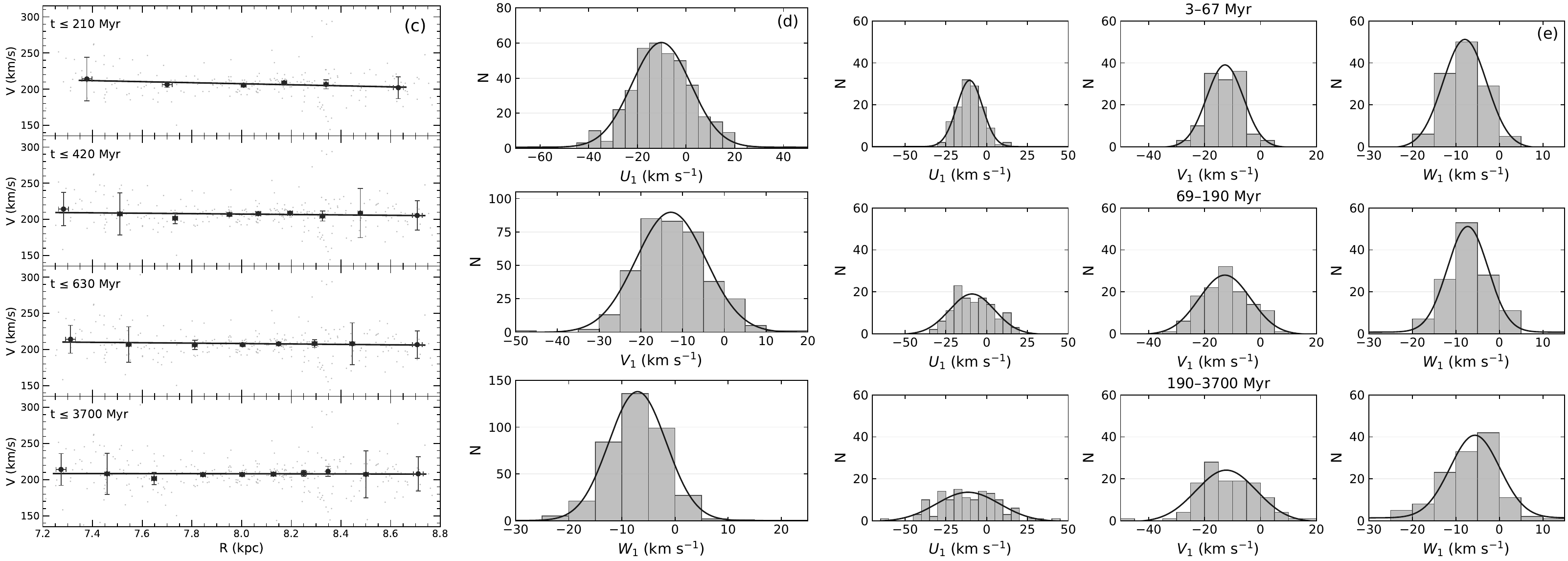}

\caption{Kinematics of 375 open clusters. Panels (a,b): differential-rotation corrections to $U,V$ versus Galactic longitude. \revnew{(c): radial-velocity-based rotation estimates versus Galactocentric radius for four cumulative age samples; grey dots are individual clusters, filled circles binned medians, and lines unweighted OLS fits; the displayed ranges do not include all individual values. (d,e): differential-rotation-corrected heliocentric velocity histograms and Gaussian fits.}}\label{fig:kinematics}
\end{figure*}

\revnew{Differential-rotation corrections $\Delta U$ and $\Delta V$ were calculated from the full-sample nominal Oort constants and cluster positions (Fig.~\ref{fig:kinematics}a,b). We use $U_1=U-\Delta U$, $V_1=V-\Delta V$ and $W_1=W$ in the subsequent velocity analysis. The adopted corrections are held fixed in the AVR perturbation tests; the Oort-constant uncertainty is not propagated through those corrections.}

\revnew{The solar motion relative to the LSR was estimated from Gaussian fits to histograms of the differential-rotation-corrected heliocentric velocity components $(U_1,V_1,W_1)$, using a bin width of 5~km~s$^{-1}$ for the full sample of 375 clusters and three age-ranked subsamples of 125 clusters each (ties retain the input order). Gaussian profiles with a constant background were fitted to the binned frequencies using unweighted nonlinear least squares. Under the assumption that the tracer distribution is centred on the local rest frame, the negative fitted centre estimates the corresponding solar-motion component; its uncertainty is the standard deviation of the fitted centres from 5,000 non-parametric bootstrap resamples of clusters with replacement, using the same histogram bins and fitting model (Appendix~\ref{app:sample}). These estimates do not explicitly correct for asymmetric drift or other systematic streaming.}

Total space-velocity dispersions $\sigma_{tot} = \sqrt{\sigma_U^2+\sigma_V^2+\sigma_W^2}$ were
computed for the full sample.
\revnew{For the AVR analysis, the 375 clusters were sorted by age (retaining catalogue order for tied ages) and divided into five groups of 75 clusters. For each group we computed the median age and sample standard deviations of the three corrected velocity components; $\sigma_{tot}$ is their quadrature sum (Table~\ref{tab:disp}). Dispersion uncertainties are standard deviations of 5,000 within-group bootstrap estimates, resampling the cluster velocity triplets with replacement; they describe sampling uncertainty. The empirical fit uses unweighted nonlinear least squares with $\log_{10}(t/\mathrm{yr})=\ln(ax-b)$ and $x=\sigma_{tot}/(\mathrm{km~s^{-1}})$. Coefficient errors are formal $1\sigma$ standard errors; dashed curves show the 95\% pointwise confidence band of the fitted mean. Additional grouping and measurement-perturbation tests are described in Appendix~\ref{app:avr}.}

\section*{\sc Results}

\begin{itemize}
    \item The Oort constants were derived from the velocity gradients of the 375 open clusters whose ages were determined in this study, considering both the full sample and three age-limited subsamples. The resulting values are summarized in Table~\ref{tab:oort}.
\revnew{The full sample ($N=375$, $t\leq3700$~Myr) yields $A=13.99\pm1.24$ and $B=-13.51\pm1.24$~km~s$^{-1}$~kpc$^{-1}$. The youngest subsample ($N=258$, nominal upper age limit 210~Myr) yields $A=17.32\pm1.33$ and $B=-10.18\pm1.33$~km~s$^{-1}$~kpc$^{-1}$. The central values suggest a general decrease in $A$ and an increase in $|B|$ with increasing upper age limit (Fig.~\ref{fig:kinematics}c), although the statistical uncertainties should be considered when interpreting these trends.}

\end{itemize}

\begin{table*}[!t]
\centering
\small
\caption{Oort constants $A$ and $B$ for cumulative age-selected samples (nominal upper age limits). $N$: number of clusters; $X,Y,Z$:
heliocentric Cartesian coordinates (pc); $dV/dR$: velocity gradient (km~s$^{-1}$~kpc$^{-1}$). \revnew{Uncertainties in $dV/dR$ are the standard errors of the fitted slopes; those in $A$ and $B$ follow from analytical propagation at fixed Galactic parameters.}}\label{tab:oort}
\begin{tabular}{cccccccc}
\hline
Group & $N$ & $X$ & $Y$ & $Z$ & $dV/dR$ & $A$ & $B$ \\
 & & (pc) & (pc) & (pc) & & (km s$^{-1}$ kpc$^{-1}$) & (km s$^{-1}$ kpc$^{-1}$) \\
\hline
$t \leq 210$ Myr  & 258 & $-73$ & 3  & $-21$ & \revnew{$-7.143\pm2.660$} & \revnew{$17.32\pm1.33$} & \revnew{$-10.18\pm1.33$} \\
$t \leq 420$ Myr  & 315 & $-49$ & 81 & $-18$ & \revnew{$-2.863\pm2.648$} & \revnew{$15.18\pm1.32$} & \revnew{$-12.32\pm1.32$} \\
$t \leq 630$ Myr  & 336 & $-45$ & 61 & $-16$ & \revnew{$-2.900\pm1.883$}  & \revnew{$15.20\pm0.94$} & \revnew{$-12.30\pm0.94$} \\
$t \leq 3700$ Myr & 375 & $-43$ & 89 & $-16$ & \revnew{$-0.484\pm2.475$}  & \revnew{$13.99\pm1.24$} & \revnew{$-13.51\pm1.24$} \\
\hline
\end{tabular}
\end{table*}

\begin{itemize}
    \item \revnew{Gaussian fits to the full-sample velocity histograms ($N=375$; Fig.~\ref{fig:kinematics}d) give $(U,V,W)_\odot=(10.17\pm0.80,12.81\pm0.56,7.05\pm0.35)$~km~s$^{-1}$. For the youngest subsample (3--67~Myr; $N=125$), the corresponding values are $(10.42\pm0.87,12.69\pm0.76,7.93\pm0.54)$~km~s$^{-1}$ (Fig.~\ref{fig:kinematics}e).}

\end{itemize}

\begin{figure*}[!t]
\centering

\includegraphics[width=0.74\linewidth]{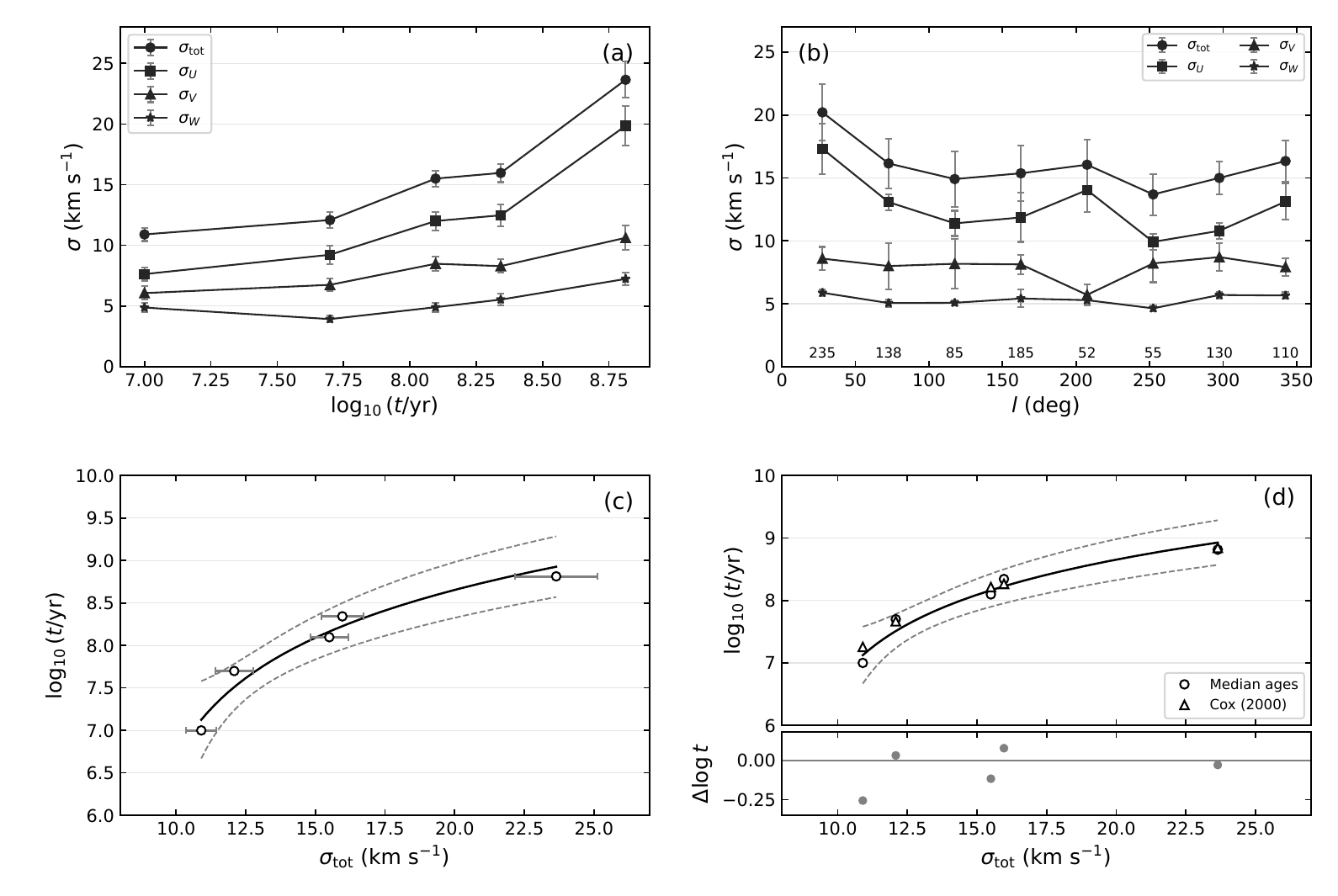}

\caption{Velocity dispersion and the age relation for 375 open clusters. \revnew{(a): dispersion components versus median logarithmic age, with bootstrap errors. (b): dispersion components versus Galactic longitude, with median ages (Myr) indicated numerically. (c): the empirical AVR fit with its 95\% pointwise confidence band; horizontal bars show bootstrap dispersion errors. (d): comparison with the calibration of \cite{Cox2000}. Open circles and triangles denote the median and Cox ages, respectively. Grey circles in the lower subpanel denote $\Delta\log t=\log t_{\rm med}-\log t_{\rm Cox}$ for the five bins.}}\label{fig:kinage}
\end{figure*}

\begin{itemize}
    \item \revnew{The adopted full-sample velocity dispersions are $(\sigma_U,\sigma_V,\sigma_W)=(13.03,8.22,5.42)$~km~s$^{-1}$ and $\sigma_{tot}=16.34$~km~s$^{-1}$. Across the longitude bins (Fig.~\ref{fig:kinage}b), lower $\sigma_U$ and $\sigma_{tot}$ values are generally observed toward the anticentre, alongside differences in median cluster age. The other components show smaller variations.}
\revnew{For the five equal-population age groups (Table~\ref{tab:disp}, Fig.~\ref{fig:kinage}a), the total dispersion increases from $10.90\pm0.54$ to $23.64\pm1.49$~km~s$^{-1}$. The unweighted nonlinear fit gives $a=493\pm72$ and $b=4134\pm882$, with $R^2=0.956$ and $R^2_{\rm adj}=0.942$ ($n=5$, $p=2$; Fig.~\ref{fig:kinage}c).}
\end{itemize}

\begin{table*}[!t]
\centering
\small
\caption{\revnew{Velocity dispersions (km~s$^{-1}$) and median logarithmic ages for the five equal-population age groups. Age ranges are the observed minima and maxima; tied boundary ages are assigned by their order in the sorted sample. Errors are within-group bootstrap standard deviations.}}\label{tab:disp}
\begin{tabular}{cccccccc}
\hline
Age range (Myr) & $N$ & $t_{\rm med}$ (Myr) & $\log_{10}(t_{\rm med}/\mathrm{yr})$ & $\sigma_U$ & $\sigma_V$ & $\sigma_W$ & $\sigma_{tot}$ \\
\hline
\revnew{3--28} & \revnew{75} & \revnew{10} & \revnew{7.000} & \revnew{$7.63\pm0.53$} & \revnew{$6.07\pm0.56$} & \revnew{$4.88\pm0.40$} & \revnew{$10.90\pm0.54$} \\

\revnew{28--95} & \revnew{75} & \revnew{50} & \revnew{7.699} & \revnew{$9.23\pm0.77$} & \revnew{$6.75\pm0.52$} & \revnew{$3.93\pm0.27$} & \revnew{$12.08\pm0.68$} \\

\revnew{100--151} & \revnew{75} & \revnew{125} & \revnew{8.097} & \revnew{$12.01\pm0.76$} & \revnew{$8.48\pm0.58$} & \revnew{$4.90\pm0.37$} & \revnew{$15.50\pm0.68$} \\

\revnew{155--335} & \revnew{75} & \revnew{220} & \revnew{8.342} & \revnew{$12.48\pm0.89$} & \revnew{$8.29\pm0.55$} & \revnew{$5.53\pm0.48$} & \revnew{$15.97\pm0.76$} \\

\revnew{335--3700} & \revnew{75} & \revnew{650} & \revnew{8.813} & \revnew{$19.85\pm1.64$} & \revnew{$10.62\pm1.00$} & \revnew{$7.23\pm0.54$} & \revnew{$23.64\pm1.49$} \\
\hline
\end{tabular}
\end{table*}

\begin{table*}[!t]
\centering
\small
\caption{Oort constants: this work vs. representative literature (km~s$^{-1}$~kpc$^{-1}$).}\label{tab:oortlit}
\begin{tabular}{lccl}
\hline
Source & $A$ & $B$ & Tracer \\
\hline
Oort (1927) \cite{Oort1927} & 19.0 & $-24.0$ & --- \\
Fricke (1967) \cite{Fricke1967} & $14.2\pm1.9$ & $-11.8\pm1.9$ & FK4 stars \\
Vasilevskis \& Klemola (1971) \cite{VasilevskisKlemola1971} & $8.9\pm3.6$ & $-12.5\pm4.0$ & AGK3 stars \\
\revnew{Bovy (2017) \cite{Bovy2017}} & $15.3\pm0.4$ & $-11.9\pm0.4$ & Main-sequence, Gaia DR1 \\
Li et al. (2019) \cite{Li2019} & $15.1\pm0.1$ & $-13.4\pm0.1$ & Main-sequence, Gaia DR2 \\
\revnew{Nelson \& Widrow (2022) \cite{NelsonWidrow2022}} & \revnew{$15.2\pm0.8$} & \revnew{$-12.4\pm0.9$} & \revnew{Gaia DR2, 500 pc volume} \\

This study (2026) & \revnew{$13.99\pm1.24$} & \revnew{$-13.51\pm1.24$} & Open clusters, Gaia DR3 \\
\hline
\end{tabular}
\end{table*}

\section*{\sc Discussion}
\subsection* {\sc Oort constants}

\revnew{Table~\ref{tab:oortlit} compares representative Oort estimates. The Gaia DR2 Gaussian-process results of \cite{NelsonWidrow2022} give $(A,B)=(15.2\pm0.8,-12.4\pm0.9)$~km~s$^{-1}$~kpc$^{-1}$ averaged within 500~pc, and $(16.2\pm0.2,-11.7\pm0.2)$ at the solar position. The volume averages differ from ours by 1.21 and 1.11~km~s$^{-1}$~kpc$^{-1}$, respectively. The spatially varying four-constant Gaia DR3 model of \cite{Akhmetov2024} is not directly equivalent to our local estimates. Relative to \cite{Li2019}, our $A$ and $B$ differ by 1.11 and 0.11~km~s$^{-1}$~kpc$^{-1}$, below our formal error of 1.24~km~s$^{-1}$~kpc$^{-1}$. Our larger errors plausibly reflect the ten binned measurements, their scatter, and differences in tracers, spatial coverage and modelling, not Gaia precision alone. Comparisons remain descriptive because systematic errors and correlations are not fully quantified.}

The classical Oort model provides a first-order description of the local Galactic rotation field. Nevertheless, its axisymmetric formulation does not explicitly account for non-axisymmetric motions, higher-order spatial variations, or vertical gradients in the velocity field. Recent Gaia-based studies employing the Ogorodnikov–Milne model and higher-order kinematic expansions have investigated these additional components \cite{Fedorov2021,Tsvetkov2023,Akhmetov2024}. Such unmodelled motions may contribute to the observed velocity gradients and scatter, potentially affecting the Oort constants inferred within the classical approximation.

\revnew{Variations in $A$ and $|B|$ among the cumulative age-selected subsamples (Table~\ref{tab:oort}, Fig.~\ref{fig:kinematics}c) are descriptive, since the samples overlap and both constants depend on the same fitted slope. At fixed $R_0,V_0$, $A-B=V_0/R_0$, and the slope-propagated errors of $A$ and $B$ are fully positively correlated. The older age bins have larger observed total dispersions (Table~\ref{tab:disp}), which is compatible with dynamical heating but does not isolate its contribution or that of asymmetric drift. Differences in spatial distributions, selection and unmodelled motions may also contribute. The constants are effective estimates within the adopted classical framework.}
A detailed analysis using a more general kinematic model is beyond the scope of the present study.

\revnew{Both $V_0/R_0$ and the fitted gradient depend on the adopted Galactic parameters. \revminor{The omission of off-diagonal Gaia covariances and the use of parallax-based errors for velocities computed with isochrone distances may affect the adopted velocity uncertainties.}}

\revnew{Recomputing the full-sample rotation analysis with the Galactic parameters of \cite{McMillan2017} and \cite{Reid2019} changes $A$ by at most 0.01 and $B$ by up to 1.47~km~s$^{-1}$~kpc$^{-1}$ (Table~\ref{tab:app_galactic}). This is a separate parameter sensitivity, not a recomputation of all space velocities. A WLS fit using weights derived from 5,000 within-bin bootstrap resamples gives $A=13.04\pm1.15$ and $B=-14.46\pm1.15$~km~s$^{-1}$~kpc$^{-1}$, within the nominal regression errors (Table~\ref{tab:app_wls}, Fig.~\ref{fig:app_wls}). The nominal OLS results are retained.}

\revnew{For the full sample, Monte Carlo standard deviations of the Oort constants are 0.35 and 0.73~km~s$^{-1}$~kpc$^{-1}$ for distance and RV perturbations separately. Joint perturbations give $A=14.66\pm0.86$ and $B=-12.84\pm0.86$~km~s$^{-1}$~kpc$^{-1}$ (means and standard deviations; Table~\ref{tab:app_oortmc}, Fig.~\ref{fig:app_oortmc}). The mean shifts of about 0.67 are smaller than the nominal formal errors of 1.24. These dispersions describe conditional measurement sensitivity and are reported separately from regression errors.}

\revnew{Excluding clusters with $|\sin l|<0.01$, 0.05, 0.10 and 0.20 changes the nominal Oort constants by at most 0.56~km~s$^{-1}$~kpc$^{-1}$ (Table~\ref{tab:app_longitude}, Fig.~\ref{fig:app_longitude}). This tests sensitivity to the longitude cuts, not the validity of the rotation prescription itself.}

\subsection*{\sc LSR}

\revnew{The Gaussian centres describe the central motion of the tracer velocity distributions and vary with age selection. The comparison in Table~\ref{tab:lsrlit} should be interpreted in light of differences in tracer populations, selection, and the treatment of asymmetric drift. Bootstrap sampling uncertainties do not include these systematic effects.}

\begin{table*}[!t]
\centering
\small

\caption{Solar-motion components relative to the LSR: this work vs. representative literature (km~s$^{-1}$). \revnew{For this study, uncertainties are bootstrap standard deviations.}}\label{tab:lsrlit}
\begin{tabular}{lcccl}
\hline
Source & $U$ & $V$ & $W$ & Tracer \\
\hline

Dehnen \& Binney (1998) \cite{DehnenBinney1998}  & $10.00\pm0.36$ & $5.23\pm0.62$ & $7.17\pm0.38$ & Main sequence, Hipparcos \\
Schönrich et al. (2010) \cite{Schonrich2010} & $11.10\pm0.72$ & $12.24\pm0.47$ & $7.25\pm0.37$ & Main sequence, Hipparcos \\

\revnew{Bobylev \& Bajkova (2019)} \cite{BobylevBajkova2019c} & $8.53\pm0.38$ & $11.22\pm0.46$ & $7.83\pm0.32$ & Open clusters, Gaia DR2 \\

\revnew{This study, Gaussian (375 OCs)} & \revnew{$10.17\pm0.80$} & \revnew{$12.81\pm0.56$} & \revnew{$7.05\pm0.35$} & Open clusters, Gaia DR3 \\

\revnew{This study, Gaussian (125 young OCs)} & \revnew{$10.42\pm0.87$} & \revnew{$12.69\pm0.76$} & \revnew{$7.93\pm0.54$} & Open clusters, Gaia DR3 \\

\hline
\end{tabular}
\end{table*}

\subsection*{\sc Velocity dispersion and Age Relation}

\revnew{Our full-sample dispersions $(\sigma_U,\sigma_V,\sigma_W)=(13.03,8.22,5.42)$~km~s$^{-1}$ are smaller than those reported for the broader cluster samples of \cite{wu_2009,Soubiran2018}. Differences in sampled volume, age distribution and selection, including the preferential disruption of older clusters, may contribute to the offset, but their relative contributions have not been quantified. The measured dispersions describe the observed distribution of cluster centre-of-mass velocities after the adopted differential-rotation correction. They may include measurement scatter, residual spatial gradients and coherent non-circular motions. Since these contributions have not been separately removed, the observed dispersions are not deconvolved intrinsic random dispersions, and the AVR is not a unique measurement of disk heating.}

\revnew{Comparing the five median ages with the values from \cite{Cox2000} at the same dispersions (Fig.~\ref{fig:kinage}d) gives a mean difference of $-0.059$~dex and a sample standard deviation of $0.132$~dex. This descriptive comparison does not independently validate the age scale. The empirical AVR is calibrated over $10.90\leq\sigma_{tot}\leq23.64$~km~s$^{-1}$ and should not be applied to individual clusters.}

\revnew{The positive age--dispersion trend persists for alternative groupings of 4--8 bins using median ages and in 2,000 Monte Carlo realizations per scenario (age only; age and velocity). The oldest group has higher observed total dispersion than the youngest in every realization, with median $R^2$ values of 0.965 and 0.928, respectively (Appendix~\ref{app:avr}). \revminor{These tests do not deconvolve measurement errors, include full velocity covariances, or account for possible metallicity-dependent systematic age offsets; the calibration remains sample- and grouping-dependent.}}

\revnew{Our results are restricted to the immediate solar neighbourhood ($d\leq1$~kpc) and describe instantaneous local kinematics; no orbital integration was performed in this study.}
\revnew{As a sample-selection cross-check, the isochrone-distance cut selects 375 of the 422 clusters; a parallax cut $\varpi\geq1$~mas selects 379, including all 375 isochrone-selected clusters. This establishes membership overlap, not invariance of the derived kinematic parameters under alternative cuts.}

\section*{\sc Summary and Conclusions}

\revnew{Using a Gaia DR3 open-cluster sample processed within a common analysis framework, we jointly estimated the Oort constants, the solar motion relative to the LSR, and the AVR as empirical diagnostics of local Galactic kinematics.}

\revnew{The Oort constants and Gaussian solar-motion estimates are broadly comparable to representative literature values. The age-selected subsamples show variations in $A$ and $B$ (Table~\ref{tab:oort}) and increasing total velocity dispersion (Table~\ref{tab:disp}). These trends are consistent with dynamical evolution, but sample selection, spatial distributions and unmodelled motions preclude a unique attribution to heating or asymmetric drift. The comparison with \cite{Cox2000} provides a reference for the empirical AVR. Our cluster sample provides a local empirical reference, restricted to 375 of 422 clusters with isochrone distances $d\leq1$~kpc from the \cite{CantatGaudin2020} source catalogue, without orbital integration. The full-sample rotational velocity gradient is consistent with zero within its formal uncertainty, indicating compatibility with a locally flat rotation curve under the adopted classical prescription. The positive age–dispersion trend persists across alternative age groupings and observational perturbation scenarios, with the oldest group exhibiting a larger total velocity dispersion than the youngest group in all Monte Carlo realizations. Although systematic motions and selection effects cannot be uniquely separated, these results support the use of nearby open clusters as empirical tracers of the local Galactic velocity field and its age-dependent dispersion.}

\section*{\sc acknowledgement}

This work was presented as an oral presentation at the \textit{32nd Young Scientists' Conference on Astronomy and Space Physics (YSC-32)}, Kyiv, Ukraine, and was supported by TÜBİTAK under Project No. MFAG-122F109. S. Taşdemir was supported by a doctoral scholarship from the Scientific and Technological Research Council of Türkiye (TÜBİTAK) through the BİDEB 2211 – National PhD Scholarship Program. This research made use of NASA's Astrophysics Data System (ADS) and the SIMBAD Astronomical Database. The author gratefully acknowledges the anonymous referee for their constructive comments and valuable suggestions, which significantly improved the clarity and scientific quality of this manuscript.

\clearpage
\onecolumn

\appendix
\raggedbottom
\captionsetup{hypcap=false}
\setcounter{section}{0}
\makeatletter
\@addtoreset{table}{section}
\@addtoreset{figure}{section}
\makeatother
\renewcommand{\thetable}{\thesection\arabic{table}}
\renewcommand{\thefigure}{\thesection\arabic{figure}}
\renewcommand{\theHtable}{appendix.\thesection.\arabic{table}}
\renewcommand{\theHfigure}{appendix.\thesection.\arabic{figure}}
\newcommand{\appcaption}[2]{\captionof{#1}{\revnew{#2}}}
\setlength{\parindent}{0pt}
\setlength{\parskip}{4pt}
\setlength{\abovecaptionskip}{5pt}
\setlength{\belowcaptionskip}{4pt}
\section{\revnew{Robustness of the Oort constants}}\label{app:oort}
\revnew{The following tests retain the nominal radial-velocity-based rotation prescription and the nominal unweighted fit as the primary result. They assess distinct sources of sensitivity rather than provide a combined uncertainty budget. Unless otherwise stated, the sample contains 375 clusters.}

\subsection*{\revnew{Adopted Galactic parameters and measurement uncertainties}}
\begin{center}
\appcaption{table}{Sensitivity to the adopted Galactic parameters. $R_0$ is in kpc, $V_0$ in km~s$^{-1}$, and $dV/dR$, $A$ and $B$ in km~s$^{-1}$~kpc$^{-1}$. Errors are formal slope or slope-propagated standard errors.}\label{tab:app_galactic}
\small
\begin{tabular}{lrrrrr}
\hline
Parameter set & $R_0$ & $V_0$ & $dV/dR$ & $A$ & $B$\\ \hline
Nominal & 8.00 & 220.0 & $-0.484\pm2.475$ & $13.99\pm1.24$ & $-13.51\pm1.24$\\
McMillan (2017) & 8.20 & 232.8 & $+0.409\pm2.485$ & $13.99\pm1.24$ & $-14.40\pm1.24$\\
Reid et al. (2019) & 8.15 & 236.0 & $+1.006\pm2.467$ & $13.98\pm1.23$ & $-14.98\pm1.23$\\ \hline
\end{tabular}
\end{center}
\revnew{For the Monte Carlo tests, 10,000 realizations per scenario were generated from independent Gaussian perturbations of the adopted distances and/or radial velocities. Non-positive distances were redrawn. The sample, sky positions, $R_0$ and $V_0$ were fixed. In each realization, $R$ was rounded to 0.001~kpc before sorting; the ten bins (nine of 37 and one of 42 clusters) were reconstructed and their medians fitted by OLS. The resulting dispersions describe conditional measurement sensitivity, not the formal regression errors.}
\begin{center}
\appcaption{table}{Monte Carlo means, standard deviations and central 68\% percentile ranges for the Oort constants, in km~s$^{-1}$~kpc$^{-1}$. The bracketed values are the 16th and 84th percentiles of the realizations.}\label{tab:app_oortmc}
\small
\begin{tabular}{lrrll}
\hline
Perturbation & Trials & SD & $A$ (mean [P16, P84]) & $B$ (mean [P16, P84])\\ \hline
Distance & 10,000 & 0.355 & 14.397 [14.052, 14.736] & $-13.103$ [$-13.448$, $-12.764$]\\
RV & 10,000 & 0.732 & 14.636 [13.966, 15.344] & $-12.864$ [$-13.534$, $-12.156$]\\
Distance and RV & 10,000 & 0.857 & 14.658 [13.851, 15.485] & $-12.842$ [$-13.649$, $-12.015$]\\ \hline
\end{tabular}
\end{center}
\begin{center}
\includegraphics[width=0.90\linewidth]{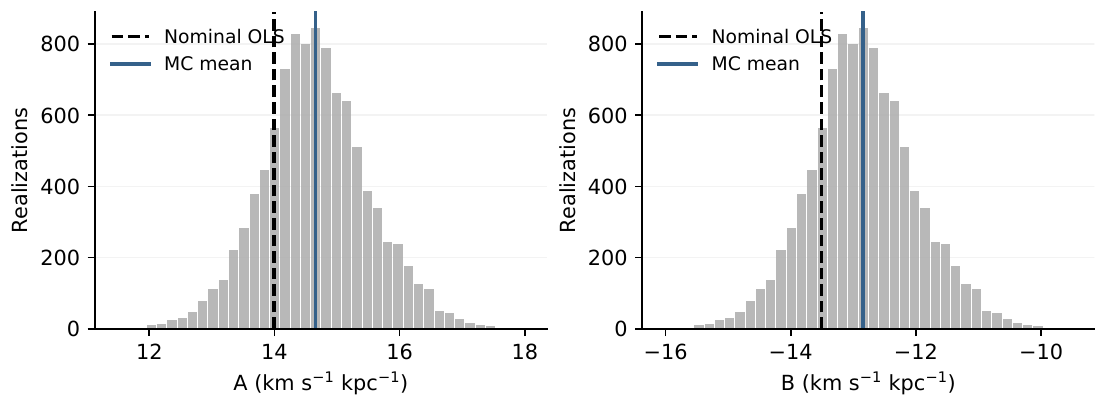}
\appcaption{figure}{Distributions from the 10,000 joint distance and RV perturbations. Dashed black lines mark the nominal OLS values; solid blue lines indicate the Monte Carlo means. At fixed Galactic parameters, $A$ and $B$ are fully correlated, with $A-B=V_0/R_0$.}\label{fig:app_oortmc}
\end{center}
\clearpage
\subsection*{\revnew{Bootstrap-based weighting and longitude sensitivity}}
\revnew{For the weighting test, each of the ten nominal bins was resampled with replacement 5,000 times (seed 20261126). The variance of its bootstrap median rotational velocities defines the inverse-variance weight for WLS; the median radii and group membership remain fixed. The quoted WLS errors are formal residual-scaled standard errors. This is not an errors-in-variables fit.}
{\centering

\appcaption{table}{Comparison of the nominal OLS and bootstrap-weighted WLS results at fixed Galactic parameters. All quantities are in km~s$^{-1}$~kpc$^{-1}$.}\label{tab:app_wls}
\small
\begin{tabular}{lrrr}\hline
Fit & $dV/dR$ & $A$ & $B$\\\hline
OLS & $-0.484\pm2.475$ & $13.99\pm1.24$ & $-13.51\pm1.24$\\
WLS & $+1.421\pm2.297$ & $13.04\pm1.15$ & $-14.46\pm1.15$\\\hline
\end{tabular}
\par}
\smallskip
{\centering

\includegraphics[width=0.57\linewidth]{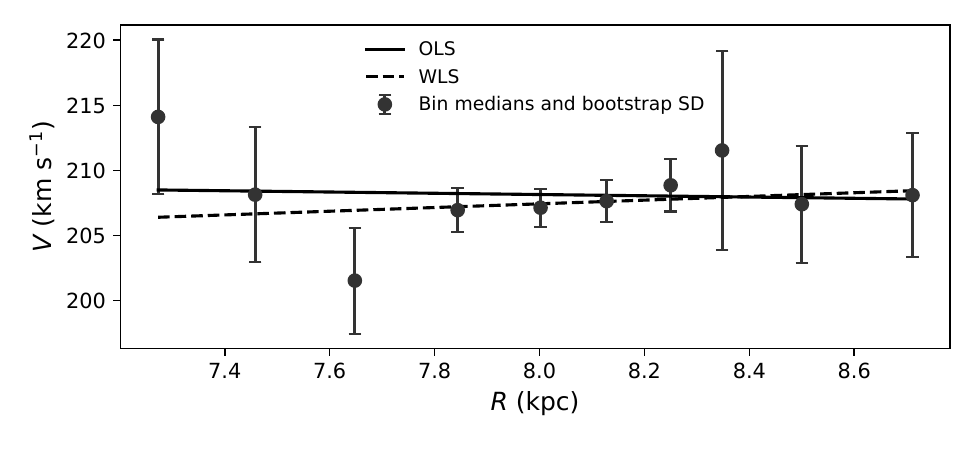}
\appcaption{figure}{Nominal bin medians with within-bin bootstrap standard deviations of median rotational velocity. Solid and dashed lines show OLS and WLS fits, respectively.}\label{fig:app_wls}
\par}
\smallskip
{\centering

\appcaption{table}{Sensitivity to excluding clusters near the Galactic centre and anticentre directions. Ten bins are reconstructed after each cut by using nine bins of $\lfloor N/10\rfloor$ clusters and assigning the remainder to the final bin; errors are formal slope-propagated standard errors. Units of the gradient and Oort constants are km~s$^{-1}$~kpc$^{-1}$.}\label{tab:app_longitude}
\small
\begin{tabular}{rrrrr}\hline
Minimum $|\sin l|$ & $N$ & $dV/dR$ & $A$ & $B$\\\hline
Nominal & 375 & $-0.484\pm2.475$ & $13.99\pm1.24$ & $-13.51\pm1.24$\\
0.01 & 372 & $-1.603\pm2.473$ & $14.55\pm1.24$ & $-12.95\pm1.24$\\
0.05 & 367 & $-0.533\pm2.434$ & $14.02\pm1.22$ & $-13.48\pm1.22$\\
0.10 & 362 & $-1.286\pm2.388$ & $14.39\pm1.19$ & $-13.11\pm1.19$\\
0.20 & 350 & $-1.423\pm3.058$ & $14.46\pm1.53$ & $-13.04\pm1.53$\\\hline
\end{tabular}
\par}
\smallskip
{\centering

\includegraphics[width=0.70\linewidth]{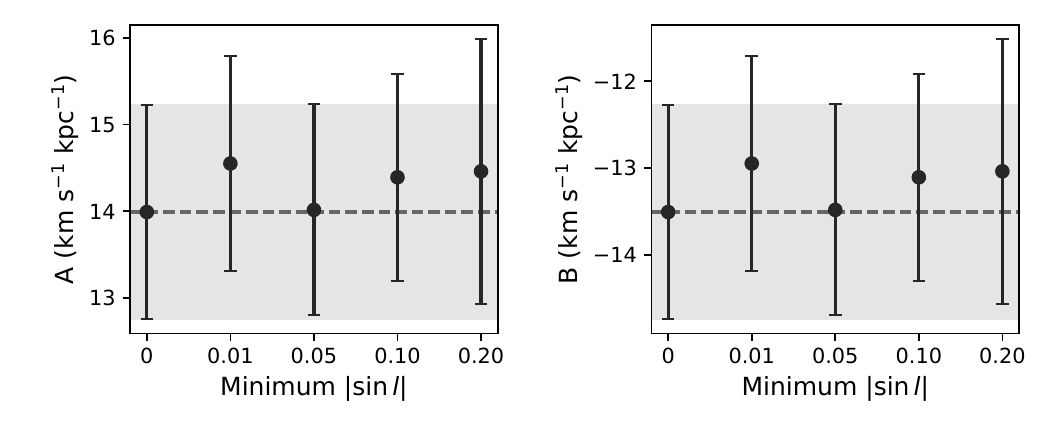}
\appcaption{figure}{Oort constants under the successive longitude cuts. Dashed lines and shaded regions denote the nominal central values and their formal $1\sigma$ errors. Error bars denote the formal errors of the alternative fits. This tests sensitivity to the cuts, not the validity of the rotation prescription itself.}\label{fig:app_longitude}
\par}
\smallskip
\clearpage
\section{\revnew{Robustness of the age--velocity dispersion relation}}\label{app:avr}

\revnew{The nominal five-bin median-age calibration (Table~\ref{tab:disp}) was tested against alternative age binning and random observational perturbations using the same cluster ages and differential-rotation-corrected velocities.}
\subsection*{\revnew{Alternative age grouping}}

\revnew{Clusters were sorted by age, retaining catalogue order for ties, and split into four to eight nearly equal-population groups. Each fit uses the median age and the quadrature sum of sample standard deviations, with unweighted nonlinear least squares and a positive logarithm argument. The five-bin row of Table~\ref{tab:app_avr_bins} is the nominal calibration.}
\begin{center}
\appcaption{table}{Alternative groupings of the 375 clusters. Coefficients refer to the same empirical functional form as the nominal calibration.}\label{tab:app_avr_bins}
\small
\begin{tabular}{rrrrr}\hline
Bins & Clusters per bin & $a$ & $b$ & $R^2$\\\hline
4 & 93--94 & 444.66 & 3418.91 & 0.990\\

5 & 75 & 493.18 & 4134.18 & 0.956\\
6 & 62--63 & 388.20 & 2586.35 & 0.851\\
7 & 53--54 & 410.60 & 2859.00 & 0.878\\
8 & 46--47 & 439.11 & 3279.76 & 0.918\\\hline
\end{tabular}
\end{center}
\begin{center}
\includegraphics[width=0.87\linewidth]{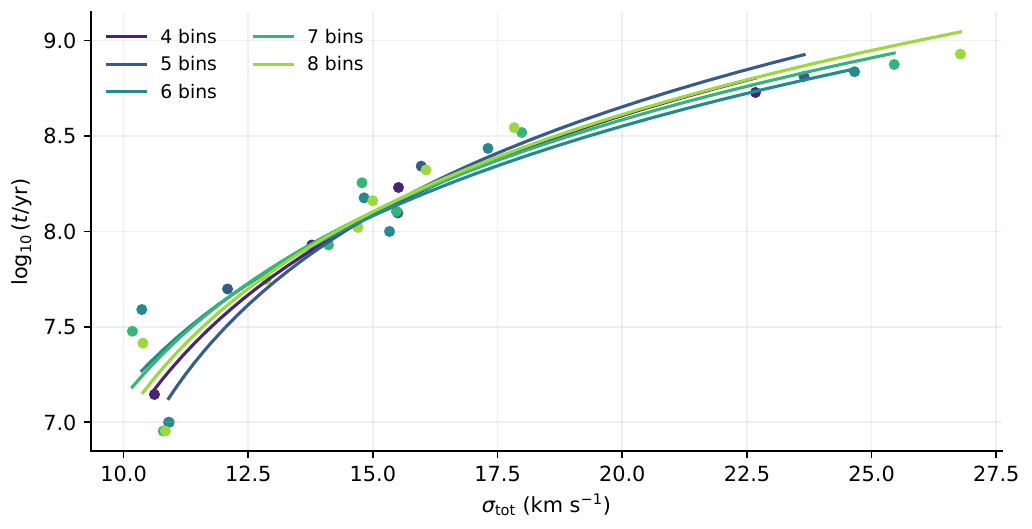}
\appcaption{figure}{Empirical AVR fits for four to eight nearly equal-population age bins. Each curve is limited to its fitted dispersion range. The positive trend persists, while the numerical calibration depends on the grouping.}\label{fig:app_avr_bins}
\end{center}
\clearpage
\subsection*{\revnew{Monte Carlo perturbation tests}}
\revnew{We generated 2,000 realizations per scenario (age only; age and velocity), drawing independent Gaussian perturbations using the adopted uncertainties and rejecting non-positive ages. Each realization re-sorts the fixed sample into five groups of 75 clusters, computes sample velocity dispersions and median ages, and repeats the nonlinear fit. The velocity perturbations use the adopted component errors, without a full covariance matrix or a recomputation of the differential-rotation corrections. \revminor{The tests neither deconvolve intrinsic dispersion nor account for possible metallicity-dependent systematic offsets in the photometric ages, whose impact has not been quantified.}}
\begin{center}
\appcaption{table}{Summary of the two AVR Monte Carlo tests. Brackets contain the 16th and 84th percentiles. $\Delta\sigma$ is the oldest-minus-youngest observed total dispersion, in km~s$^{-1}$.}\label{tab:app_avr_mc}
\small
\begin{tabular}{lrrll}\hline
Scenario & Trials & $\Delta\sigma>0$ & Median $R^2$ [P16, P84] & Median $\Delta\sigma$ [P16, P84]\\\hline
Age only & 2,000 & 2,000/2,000 & 0.965 [0.950, 0.976] & 12.66 [12.50, 12.80]\\
Age and velocities & 2,000 & 2,000/2,000 & 0.928 [0.883, 0.962] & 11.96 [11.52, 12.37]\\\hline
\end{tabular}
\end{center}
\begin{center}
\appcaption{table}{Percentiles of the fitted AVR coefficients in the perturbation tests. The ranges describe the distributions of the alternative fits, not confidence intervals on the nominal coefficients.}\label{tab:app_avr_coeff}
\small
\begin{tabular}{lrrrrrr}\hline
& \multicolumn{3}{c}{$a$} & \multicolumn{3}{c}{$b$}\\
Scenario & P16 & Median & P84 & P16 & Median & P84\\\hline
Age only & 464.65 & 474.26 & 483.74 & 3744.80 & 3881.52 & 4017.03\\
Age and velocities & 471.81 & 494.25 & 518.82 & 4004.02 & 4336.15 & 4726.61\\\hline
\end{tabular}
\end{center}
\begin{center}
\includegraphics[width=0.94\linewidth]{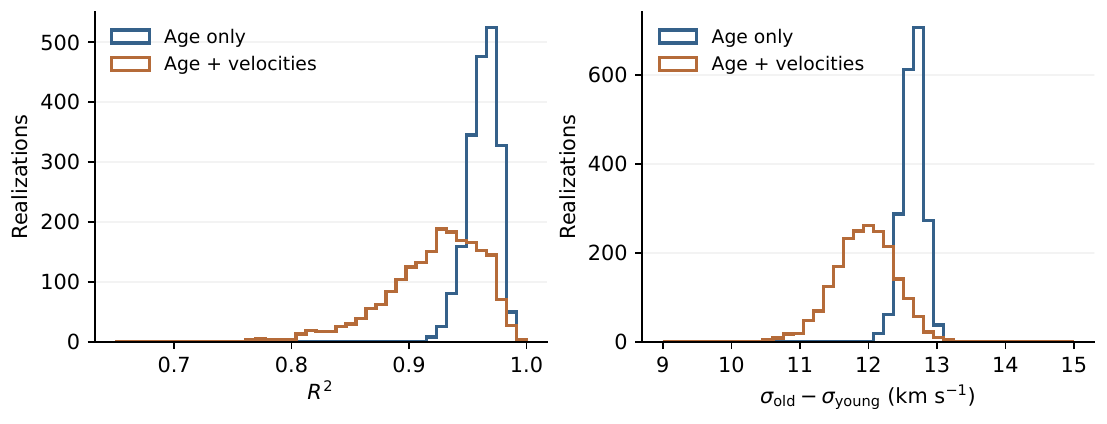}
\appcaption{figure}{Distributions of $R^2$ and the oldest-minus-youngest observed total dispersion from the two Monte Carlo scenarios. Each scenario comprises 2,000 realizations with newly constructed age groups. The positive difference persists in all tested realizations.}\label{fig:app_avr_mc}
\end{center}
\medskip

\clearpage
\section{\revnew{Sample statistics}}\label{app:sample}

\revnew{The sample sizes for the individual kinematic analyses, radial-velocity coverage, and membership probability thresholds are summarized in Tables~\ref{tab:app_counts}--\ref{tab:app_prob}. The AVR uses five equal groups of 75 clusters (Appendix~\ref{app:avr}).}
\begin{center}
\appcaption{table}{Sample sizes for the main analyses and selection checks.}\label{tab:app_counts}
\small
\begin{tabular}{lr}\hline
Analysis or selection & Number\\\hline
Initial astrophysical sample & 422 clusters\\
Literature metallicity / fitted metallicity (initial) & 196 / 226 clusters\\
Isochrone distance $d\leq1$~kpc & 375 clusters\\
Literature metallicity / fitted metallicity (kinematic) & 175 / 200 clusters\\
Alternative parallax cut $\varpi\geq1$~mas & 379 clusters\\
Intersection of the two distance selections & 375 clusters\\
Oort cumulative age samples & 258 / 315 / 336 / 375 clusters\\
Oort regression points & 6 / 9 / 8 / 10 bins\\
Gaussian LSR, full sample & 375 clusters\\
Gaussian LSR, three age groups & 125 / 125 / 125 clusters\\

AVR nominal age groups & \revnew{75 / 75 / 75 / 75 / 75 clusters}\\\hline
\end{tabular}
\par\smallskip

\end{center}
\begin{center}
\appcaption{table}{Recorded number of RV members per cluster in the 375-cluster kinematic sample.}\label{tab:app_rv}
\small
\begin{tabular}{rr}\hline
RV members per cluster & Number of clusters\\\hline
2 & 1\\
3--4 & 7\\
5--9 & 25\\
10--19 & 101\\
20--49 & 160\\
50--99 & 51\\
$\geq100$ & 30\\\hline
Total & 375\\\hline
\end{tabular}
\end{center}

\revnew{The RV member counts sum to 15,989, with a median of 28 and an interquartile range of 15--46. Table~\ref{tab:app_prob} gives the adopted membership thresholds and the corresponding RV member counts. Higher thresholds were adopted on a cluster-by-cluster basis to reduce possible field-star contamination (Data and Methodology).}
\begin{center}
\appcaption{table}{Membership probability thresholds used for the mean RV estimates.}\label{tab:app_prob}
\small
\begin{tabular}{rrrr}\hline
Threshold & Clusters & Recorded RV members & RV members per cluster (range)\\\hline
0.5 & 362 & 15,453 & 2--499\\
0.7 & 1 & 19 & 19\\
0.8 & 1 & 43 & 43\\
0.9 & 11 & 474 & 8--186\\\hline
Total & 375 & 15,989 & 2--499\\\hline
\end{tabular}
\end{center}

\clearpage
\subsection*{\revnew{Sampling uncertainties of the Gaussian centres}}
\revnew{The corrected cluster velocity triplets were resampled with replacement within the full sample and each fixed age subsample (5,000 draws per sample; random seed 20261127). The three age groups contain the first, middle and last 125 clusters in increasing age order, with ties retaining the input order. In every draw, the 5~km~s$^{-1}$ histogram bins were held fixed and the Gaussian plus constant background was refitted by unweighted nonlinear least squares. Bin edges span $[-70,50]$ for $U_1$, $[-50,20]$ for $V_1$, and $[-30,25]$ (full sample) or $[-30,15]$ (age groups) for $W_1$, in km~s$^{-1}$. The sign-reversed nominal centres are the solar-motion estimates, and the standard deviations of the resampled centres quantify their sampling uncertainties. Fits were required to converge to a positive-amplitude Gaussian with a centre within the histogram range and a finite, positive width (accepted numerical range $e^{-2}<\sigma<e^6$ in km~s$^{-1}$); unsuccessful fits were retried with sample-based starting values. One fit each for $V_\odot$ and $W_\odot$ in the oldest group did not meet these criteria and was omitted. Table~\ref{tab:app_lsr_boot} reports the successful counts and compares the formal and bootstrap uncertainties. Figure~\ref{fig:app_lsr_boot} shows the distributions for the two samples in Table~\ref{tab:lsrlit}. These uncertainties are conditional on the adopted corrected velocities, grouping and binning; they do not include systematic effects or measurement-error propagation.}
\begin{center}
\appcaption{table}{Gaussian centres and sampling uncertainties. Ages are observed group ranges (Myr); all velocity quantities are in km~s$^{-1}$. SE: formal fit standard error; SD: bootstrap standard deviation; intervals: 16th and 84th percentiles.}\label{tab:app_lsr_boot}
\small
\begin{tabular}{llcrrrcr}\hline
Sample & Age & Comp. & Centre & SE & SD & Percentiles & Fits\\\hline
Full & 3--3700 & $U_\odot$ & 10.17 & 0.45 & 0.80 & [9.37, 10.95] & 5000 \\
 &  & $V_\odot$ & 12.81 & 0.39 & 0.56 & [12.25, 13.36] & 5000 \\
 &  & $W_\odot$ & 7.05 & 0.07 & 0.35 & [6.71, 7.40] & 5000 \\
Young & 3--67 & $U_\odot$ & 10.42 & 0.20 & 0.87 & [9.54, 11.27] & 5000 \\
 &  & $V_\odot$ & 12.69 & 0.64 & 0.76 & [11.94, 13.44] & 5000 \\
 &  & $W_\odot$ & 7.93 & 0.13 & 0.54 & [7.40, 8.46] & 5000 \\
Intermediate & 69--190 & $U_\odot$ & 8.99 & 1.07 & 1.65 & [7.40, 10.57] & 5000 \\
 &  & $V_\odot$ & 12.74 & 0.65 & 1.01 & [11.73, 13.72] & 5000 \\
 &  & $W_\odot$ & 7.27 & 0.29 & 0.52 & [6.74, 7.77] & 5000 \\
Old & 190--3700 & $U_\odot$ & 11.42 & 1.95 & 2.08 & [9.39, 13.48] & 5000 \\
 &  & $V_\odot$ & 12.23 & 1.12 & 1.41 & [11.00, 13.58] & 4999 \\
 &  & $W_\odot$ & 5.62 & 0.73 & 0.89 & [4.65, 6.41] & 4999 \\
\hline
\end{tabular}
\end{center}
\begin{center}
\includegraphics[width=0.64\linewidth]{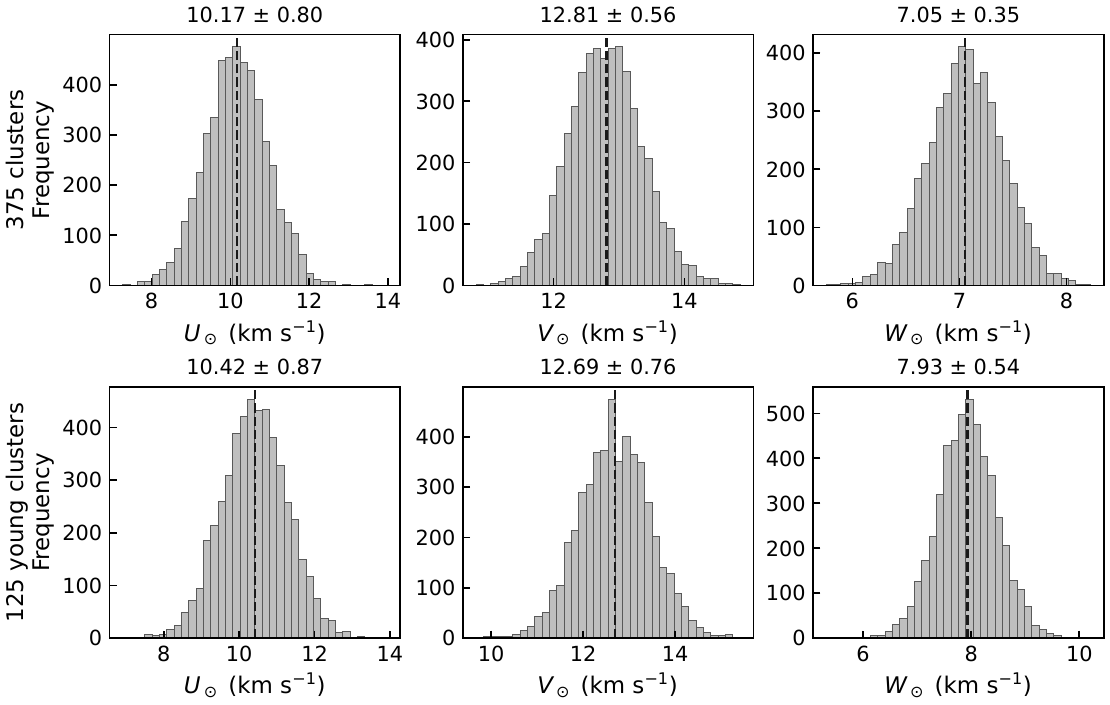}
\appcaption{figure}{Bootstrap distributions of the solar-motion components for the full sample (top) and youngest group (bottom). Dashed lines denote the nominal Gaussian centres; panel titles give the nominal estimates and bootstrap standard deviations in km~s$^{-1}$.\label{fig:app_lsr_boot}}
\end{center}

\end{document}